\documentclass{aa}  

\usepackage{graphicx}
\usepackage{txfonts}
\usepackage{lipsum}
\usepackage{subcaption}         
\usepackage{lscape}             
\usepackage{placeins}           

\usepackage{colortbl}
\usepackage{tabularx}
\usepackage{float}
\usepackage{lipsum}
\usepackage{xcolor}
\usepackage{lineno}
\usepackage{placeins}
\usepackage{hyperref}
\usepackage{siunitx}
\usepackage{multirow}
\hypersetup{
  colorlinks,
  citecolor=blue,
  linkcolor=blue,
  urlcolor=blue}
\usepackage{upgreek}

\linenumbers

\begin{document}

\title{The black hole impostor HD\,96670 has a variable radio counterpart}
\subtitle{Evidence for colliding winds in a O + stripped helium star binary}
\titlerunning{Evidence for colliding winds in an O + stripped helium star binary}

\author{U. I\c{s}sever\inst{1}
\and J. van den Eijnden\inst{1}\thanks{Corresponding author: a.j.vandeneijnden@uva.nl}
\and J. Bodensteiner\inst{1}
\and B. Marcote\inst{2,3}
\and M. Stoop\inst{1,4}
\and S. Brands\inst{1}
}

\institute{Anton Pannekoek Institute for Astronomy, University of Amsterdam, Postbus 94249, 1090 GE Amsterdam, The Netherlands 
\and Joint Institute for VLBI ERIC, Oude Hoogeveensedijk 4, 7991 PD Dwingeloo, The Netherlands  
\and ASTRON, Netherlands Institute for Radio Astronomy, Oude Hoogeveensedijk 4, 7991 PD Dwingeloo, The
Netherlands 
\and Max-Planck-Institut für Astronomie, Königstuhl 17, 69117 Heidelberg, Germany 
}

\date{Received MM DD, YYYY}

\abstract
{HD\,96670 was recently identified as the first known Galactic binary containing an O-type (super)giant and an intermediate-mass stripped helium star, replacing its previously proposed black-hole X-ray binary classification. Its unusually bright and variable X-ray emission and highly variable optical wind line profiles suggests the presence of colliding stellar winds.}
{We investigated the radio properties of HD\,96670 to test the proposed wind-collision scenario and investigate the properties of the stripped star's wind.}
{We observed HD\,96670 with the Australia Telescope Compact Array with six observations on consecutive days, sampling almost one complete 5.28-day orbit.}
{We report the discovery of the variable radio counterpart of HD\,96670, detected in all six observations with flux densities between 65 and 124~$\upmu$Jy. The radio flux density varies by a factor of $1.9\pm0.3$, and shows evidence for phase-locked variability. The radio spectral index remains consistent with being flat throughout the campaign. The measured radio positions are consistent with the \textit{Gaia} position of HD\,96670 within their astrometric uncertainties. The observed radio properties favor synchrotron emission from a wind-collision region and are inconsistent with a substantial contribution of thermal emission from the O-star wind.}
{We propose that the observed radio spectrum arises from significant free-free absorption in the short-orbit binary or from Razin suppression, where the latter interpretation requires weaker shock magnetic fields then typically seen in intra-binary shocks. We discuss the implications of both interpretations for the strength of the stripped star's wind and finally issue a warning for the search for weakly accreting black holes: in the absence of the stripped star identification, these radio observations would likely have been misintepreted as further evidence for an accreting black hole.}

\maketitle
\nolinenumbers

\section{Introduction}

The great majority of the predicted Galactic stellar-mass black hole (BH) population remains undiscovered. Based on stellar evolution modelling and studies of the enrichment of the interstellar medium (ISM), it is expected that up to $10^8$ stellar-mass BHs could reside in the Milky Way \citep{1998ApJ...496..155S,2016ApJS..222...15T}. Less than a hundred of these Galactic BHs have been found, however. Most known stellar-mass BHs and BH candidates are found in X-ray binaries, where accretion from a binary companion star makes them bright and often transient X-ray sources \citep[see e.g.,][for recent catalogs]{2016A&A...587A..61C,avakyan2023,neumann2023}. Spectroscopic and astrometric searches for BHs in wide, non-accreting binaries have returned a growing number of identifications in recent years \citep[][]{2018MNRAS.475L..15G,2022A&A...664A.159M,2022NatAs...6.1085S,2023MNRAS.521.4323E,2023MNRAS.518.1057E,2024A&A...686L...2G}, although other candidates have subsequently been found not to host a BH \citep[e.g.,][]{2020A&A...639L...6S}. Finally, several candidate isolated BHs have been found via gravitational microlensing of a background star \citep{2016MNRAS.458.3012W}, of which one BH was confirmed via follow-up astrometric observations \citep{2022ApJ...933...83S,2022ApJ...933L..23L,2023ApJ...955..116L,2025ApJ...983..104S}. 

One potential – but hard to detect – contaminant in searches for wide-binary BHs are intermediate-mass stripped helium stars. These helium stars, whose outer hydrogen-rich layers have been removed in prior binary interactions \citep[e.g.,][]{2012Sci...337..444S}, have masses in between sub-dwarf helium stars and Wolf Rayet stars: at $\sim 2-8$ $M_\odot$, their binary motion signatures are similar to those of BHs (with masses $\gtrsim 3$ $M_\odot$). The high temperatures of their exposed helium cores \citep[$>50$~kK;][]{2017A&A...608A..11G} lead to weak optical signatures that are easily outshined by their binary companion. The lack of detected optical signatures may then be misinterpreted as the presence of a BH. 

Intermediate-mass stripped helium stars are the result of binary stripping of stars with initial masses of $\sim 8-25$ $M_\odot$. As the majority of such massive stars reside in binaries and $\sim 70$\% are expected to interact with their companion star, intermediate-mass stripped helium stars are expected to be common. Recently, \citet{2023Sci...382.1287D} reported the first population of such stars, discovered in the Large and Small Magellanic Cloud (LMC/SMC). Surprisingly, \citet{2023ApJ...959..125G} inferred stellar wind mass-loss rates for the stars in this population below prior predictions ($\dot{M}_{\rm wind} \lesssim 10^{-9}$ $M_\odot$~yr$^{-1}$). The low metallicity of the LMC and SMC has been hypothesized to play a role in explaining these low mass loss rates. However, the lack of Galactic, higher metallicity comparison measurements currently limits such inferences. 

In this context, HD\,96670 is a system of great interest. It is a Galactic triple system, consisting of a single-line spectroscopic binary (SB1) with a 5.28-day orbit and a third companion at $\sim 30$ mas separation \citep[$\sim100$ AU;][]{2014ApJS..215...15S,2021ApJ...913...48G}. The inner binary is the first system in the Milky Way known to consist of an O8.5 giant primary ($22.7M_\odot$) and an intermediate-mass stripped helium star \citep[$\sim50$ kK, $\sim 4.5M_{\odot}$;][]{2025A&A...696A..84N}. \citet{2025A&A...696A..84N} revealed this configuration through the optical light curve of HD\,96670 obtained by the Transiting Exoplanet Survey Satellite (\textit{TESS}), which reveals two eclipses of unequal depth per orbital period. 

Prior, \citet{2021ApJ...913...48G} had instead classified the system as a faint BH high-mass X-ray binary candidate, given the absence of spectroscopic features from the secondary, their secondary mass estimate of $6.2M_\odot$, and the detection of hard X-ray emission from the binary. In this interpretation, the X-ray luminosity of HD 96670 was straightforward to interpret as low-level accretion from the O-star’s stellar wind onto the BH. The stripped-star classification of \citet{2025A&A...696A..84N} necessitates an alternative explanation. \citet{2025A&A...696A..84N} note that the X-ray emission is harder and brighter than expected for the O star alone \citep[also, e.g.,][]{2011ApJS..194....7N,2016AdSpR..58..809M}. Using archival X-ray observations, taken across a decade, they furthermore report evidence for phase-locked X-ray variations along the orbit. Such X-ray variability is suggestive of a wind collision region in the binary, where the two stellar winds collide and shock-heat the gas to X-ray-emitting temperatures \citep[see e.g.,][for a catalog of sources]{2013A&A...558A..28D}. Importantly, if the existence of this wind collision region is confirmed, its properties can be used to constrain the stellar winds that power it -- offering a pathway to investigate the wind of a Galactic stripped helium star. 

Because particle acceleration in wind collision shocks can lead to synchrotron radio emission, we investigated the presence of colliding winds in HD\,96670 through observations with the Australia Telescope Compact Array (ATCA). In this paper, we present the discovery of a time-variable radio counterpart of HD\,96670. After introducing the observations and their results, we discuss the physical origin of this variable emission. While continued radio monitoring is needed to confirm our inferences, we conclude that a wind collision region within the inner, 5.28-day binary period provides a natural explanation for our results. 

\section{Observations}

We observed HD\,96670 with ATCA during six epochs (Project Code C3759, PI Van den Eijnden), starting each observation at the same UTC time on six consecutive days (12 to 17 March 2026). With five days separation between the first and last observation, we sample almost the entire 5.28 day orbit. The observations were performed using the new BIGCAT correlator at C and X band, providing frequency coverage between 4.3 and 12 GHz across four subbands with 1920 MHz bandwidth. We used a standard calibration setup with 1934$-$638 as primary calibrator (bandpass, flux density scale) and the nearby source 1109$-$56 as secondary calibrator (complex gains). The array was in its most extended 6D configuration during the observations, providing resolutions of a few arcseconds for the used frequency band. HD\,96670 is located on the Galactic Plane; in combination with the observing frequencies, the 6D configuration minimizes the probability of chance alignment with a background source and reduces imaging issues due to diffuse Galactic emission. All observational details are listed in Table \ref{tab:observations}. The reproduction package of this paper contains the data from these observations as well as all scripts necessary to reproduce their analysis, as described below. 

We performed standard data curation, calibration, and imaging steps using the Common Astronomy Software Application (\textsc{casa}) version 6.7.3.21 \citep{casa2022}. We performed data quality checks using a combination of automatic flagging routines and visual inspection; in particular, we removed the shortest baseline (ca04 -- ca05; 77 meter, probing scales of $\sim 1-3$ arcmin), which showed significantly enhanced signal during the observations, likely due to extended emission in the field. In all six observations, we also removed a significant number of spectral windows at the upper end of the frequency range due to substantial RFI, resulting in an effective maximum frequency of 10.7 or 10.9 GHz, depending on the observation. We then followed standard calibration routines and used \textsc{tclean} to image the resulting measurement sets. Specifically, we used the Hogbom deconvolver and a robust parameter of 0.5, optimizing between sensitivity and the suppression of sidelobes. We measured source flux densities in the image plane by fitting a two-dimensional Gaussian point source, fixing its major and minor axis and orientation to those of the synthesized beam. The image RMS was measured across ten source-free regions offset from the target, but close to the pointing centre to alleviate primary beam effects. Finally, we repeated the imaging and flux density measurements for each observation in four equal-width sub bands, leveraging the broad BIGCAT bandwidth to create low-resolution radio spectra for the target. 

\section{Results}

\begin{figure}
    \centering
    \includegraphics[width=0.5\textwidth]{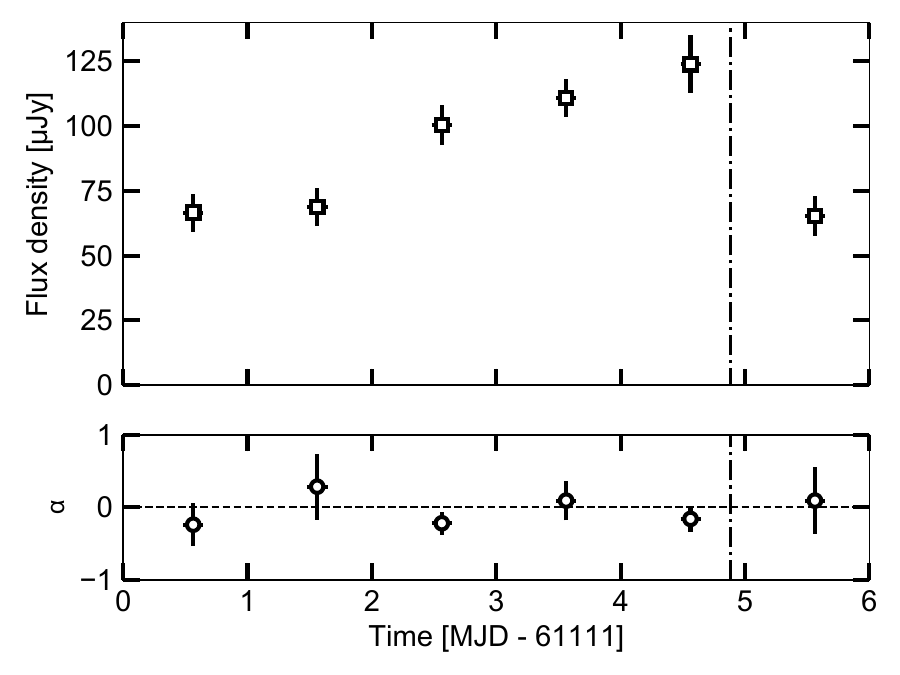}\\
    \caption{The flux density (top) and spectral index $\alpha$ of HD\,96670 as a function of time. The dash-dotted vertical line indicates the time of conjunction during the six plotted days.}
    \label{fig:LC}
\end{figure}

We detected significant radio emission from  HD\,96670 in each of the six ATCA observations. As shown in Figure \ref{fig:LC}, we measure a variable flux density that ranges from $65.3\pm7.6$ $\upmu$Jy to $123.9\pm11.1$ $\upmu$Jy. These flux densities are the full-band flux densities measured from the entire bandwidth available after flagging. Assuming a Gaia DR3 distance of $3282^{+312}_{-288}$ pc \citep{Bailer-Jones2021}, they correspond to specific luminosities of $(8.4\pm1.0)\times10^{17}$ erg~s$^{-1}$~Hz$^{-1}$ and $(1.60\pm0.14)\times10^{18}$ erg~s$^{-1}$~Hz$^{-1}$. The ratio between the maximum and minimum measured flux densities is $1.9\pm0.3$. All measured full-band flux densities are listed in Table \ref{tab:observations}, while the sub-band flux density measurements are listed in Table \ref{tab:subbands}. HD\,96670 is detected at a full-band signal-to-noise ratio between 8.6 and 15.4 across the observations. 

The radio position of HD\,96670, determined from the observation with the highest signal-to-noise (epoch 4), is

\begin{align*}
    &\text{RA (J2000)} = 11\text{h }07\text{m }13.896\text{s } \pm 0.010\text{s } \\
    &\text{Dec (J2000)} = \ang{-59}\text{ }\ang{;52}\text{ }\ang{;;23.08}\text{ }\pm \text{ }\ang{;;0.37}
\end{align*}

The uncertainty on the position is calculated as one tenth of the synthesized beam size, limited by the absolute astrometric uncertainty. The positions measured for HD\,96670 in all six epochs are listed in Table \ref{tab:observations}, alongside their separation from the \textit{Gaia} DR3 position and error on the position \citep{2023A&A...674A...1G}. The radio positions are consistent with each other; for five out of six epochs, they are consistent within errors with the \textit{Gaia} position. As the positional errors are given at $1\sigma$, this number is as expected. Furthermore, the one observation with larger separation ($\sim 1.4 \times \sigma$), is also the observation with significantly higher RMS noise levels. All together, we conclude that the radio positions further confirm the association between the radio source and HD\,96670. 

\begin{figure*}
    \centering
    \includegraphics[width=\textwidth]{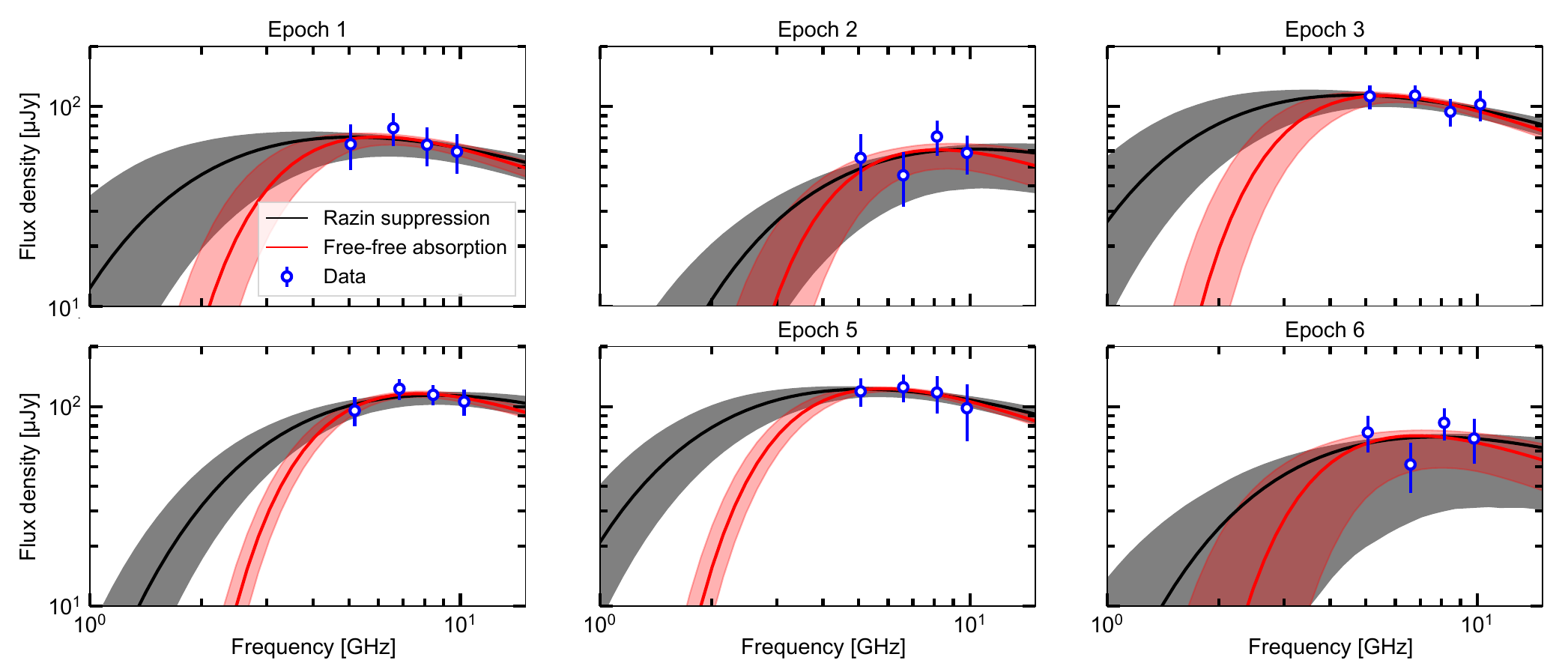}\\
    \caption{The sub-band spectra of the six ATCA epochs (blue markers), fitted with either a free-free-absorpted shock model (red line and contour) or a Razin-suppressed shock model (black line and contour). The contours indicates the $1\sigma$ confidence interval of the fit, calculated from $10^5$ model draws. At frequencies below the current ATCA data, the three brightest epochs (3, 4, and 5) show a significant difference between the two models that may be detectable in future observations.}
    \label{fig:allspectra}
\end{figure*}

\begin{figure}
    \centering
    \includegraphics[width=0.5\textwidth]{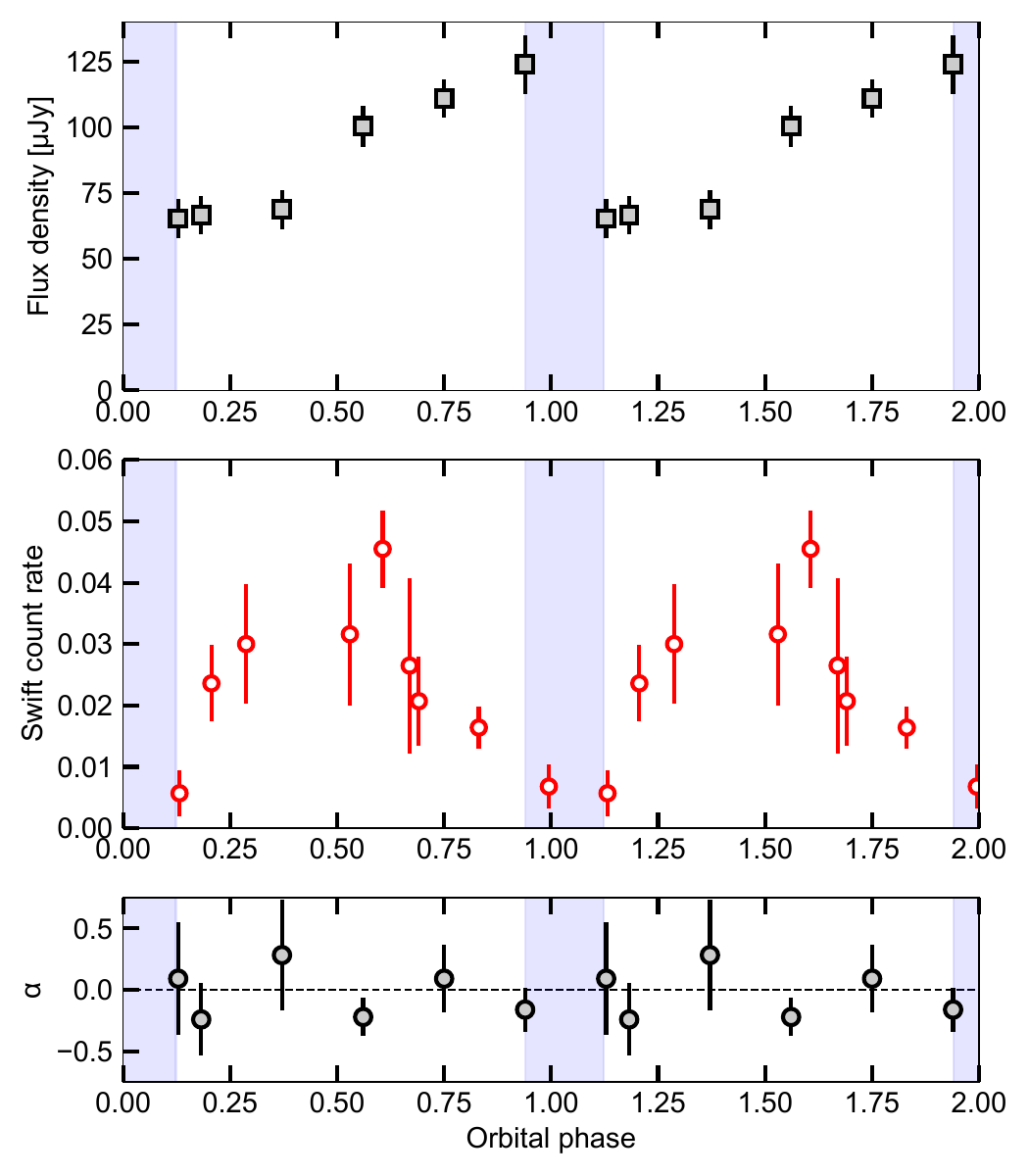}\\
    \caption{The ATCA radio flux density (top; grey squares), \textit{Swift} X-ray flux (middle; red circles), and radio spectral index $\alpha$ (bottom) of HD\,96670 versus orbital phase. Phase zero is defined as conjuction with the O8.5 (super)giant  in front. The light blue shaded bands indicate the phase of periastron with its uncertainty, following \citet{2025A&A...696A..84N}. We repeat the data for two orbits to highlight the apparent phase-locked behaviour in both radio and X-rays.}
    \label{fig:folded}
\end{figure}

We measure the spectral indices $\alpha$ using a log-linear least-squares fit (where the flux density $S_\nu \propto \nu^\alpha$), and show them in Figure \ref{fig:LC}. The measurements have a typical uncertainty of $\Delta \alpha \sim 0.15 - 0.45$. At this accuracy, all measured values are consistent with a non-changing, flat radio spectrum\footnote{We confirmed these measurements by re-imaging the observations using the \textsc{mtmfs} deconvolver, yielding images and spectral index maps across the entire observed bandwidth. We obtain consistent spectral index measurements with slightly poorer uncertainties.}. Importantly, the six measured values do not show evidence for a non-changing inverted spectrum, as expected for thermal stellar wind emission \citep[e.g., $\alpha \approx 0.6$;][]{wright1975,panagia1975}, or for a steep spectrum expected for unabsorbed synchrotron shock emission \citep[e.g., $\alpha \lesssim -0.5$;][]{longair2011}. We do not find any evidence for a correlation between spectral shape and flux density (Spearman Rank test p-value of $0.96$; robust against Monte-Carlo randomization of $S_\nu$ and $\alpha$ with their uncertainties). The full spectra for all six epochs are shown in Figure \ref{fig:allspectra}. The fits shown in this Figure are discussed in Section \ref{sec:disc1b}.

In Figure \ref{fig:folded}, we plot the radio flux densities and spectral indices as a function of orbital phase, using the ephemeris in \citet{2025A&A...696A..84N}: we set $T_0 = 2460064.890$ JD and $P=5.28388$ days. In this definition, phase zero refers to conjunction, with the O star in front of its stripped helium companion. We note that periastron, as inferred by \citet{2025A&A...696A..84N}, occurs only $\sim 3$ hours after conjunction ($0.022$ orbital phase), although this periastron measurement has a $0.483$ day uncertainty. The first flux density measurement in orbital phase is the final one of the campaign, highlighting that the source returns to the same, low flux density levels after its peak right before conjunction. 

From repeating the data twice in orbital phase, we find evidence that HD\,96670 shows apparent phase-locked radio behavior in this first observing campaign. We also plot, in red, the \textit{Swift}/X-ray Telescope count rates (all grades) from \citet{2025A&A...696A..84N}. While these observations are taken across a large number of non-consecutive orbits, and HD\,96670 is faint for \textit{Swift}, \citet{2025A&A...696A..84N} conclude that the X-rays display evidence for phase-locked modulations (we note that the relatively uncertainty on the period is $\sim 3\times10^{-5}$, implying that the extrapolated orbital phases across different orbits are reliable). The apparent phase-locked radio variability peaks at a different orbital phase than the X-rays, offset by approximately half the orbit. 

\section{Discussion}

We report the discovery of a variable radio counterpart of the BH impostor HD\,96670. In the remainder of this work, we will show how a wind-wind collision within the inner binary system appears to be the most likely origin of the radio emission (Section \ref{sec:disc1}) and discuss the origin of the radio spectral shape (Section \ref{sec:disc1b}). We will also discuss future observations necessary to confirm the wind-collision interpretation and put our observations in broader context: we will discuss how, without the \textit{TESS} eclipses and dedicated spectroscopic characterization, the radio emission of HD\,96670 would have further strengthened the -- now unlikely -- case for an accreting BH (Section \ref{sec:disc2}). 

\subsection{Is the radio emission of HD\,96670 wind or shock driven?}
\label{sec:disc1}

Under the assumption that the wind of the O8.5 (super)giant has a higher mass loss rate than the stripped helium star, we first consider whether this wind alone could be responsible for the observed radio emission. The stellar winds of massive stars are known thermal radio emitters, via optically thick free-free emission from the radio photosphere of the wind. Following the theoretical formulations by \citet{wright1975} \citep[see also][]{panagia1975}, we derive that the maximum radio brightness of HD\,96670 requires a wind mass loss rate of $\dot{M}_{\rm wind} \approx 8.5\times10^{-6} (v_{\infty}/2250\text{ km s}^{-1})$ $M_\odot$~yr$^{-1}$, where $v_{\infty}$ is the wind's terminal velocity. Here, we have assumed a wind temperature of $\sim 10^4$ K, the system's Gaia DR3 distance, and an observing frequency of $8$ GHz. We have also set the mean atomic weight per electron ($\mu$) to 1.2 and the charge $Z$ and ratio of electrons to ions $\gamma$ to 1. We calculate the gaunt factor explicitly following \citet{longair2011}. We scale to a velocity of $2250$ km~s$^{-1}$, which sits at the low end of typical terminal velocities observed for Galactic O8, O8.5, and O9 stars \citep{1990ApJ...361..607P}.

Several lines of reasoning argue against this single-wind origin, however. Importantly, the shape of the spectrum ($\alpha \approx 0$) is inconsistent with the expected thermal wind spectrum of $\alpha = 0.6$. The wind's spectral shape may be altered by continuing wind acceleration in the radio photosphere or by additional free-free absorption from other objects in the triple system. However, both effects would cause $\alpha$ to increase further \citep[see also, e.g., the discussion in][]{2025MNRAS.543..862V}. The flat spectrum is consistent with optically thin thermal wind emission; however, to push the radio photosphere down to the stellar surface of the O8.5 (super)giant \citep[$\sim 12.9$ $R_\odot$;][]{2025A&A...696A..84N}, its density would need to drop so much that its overall flux density at 8 GHz would decrease to sub-nano-Janksy level. 

Furthermore, the mass loss rate inferred above is substantially higher than typically reported for stars of similar  stellar type \citep[e.g., O6I to O9I; see][]{1996A&A...305..171P,2018A&A...613A..12M,2021A&A...655A..67H}. Moreover, the radio photosphere of the wind is located $\sim 3.8\times10^3$ $R_\odot$ from the star, calculated following \citep{wright1975} with the same assumptions as above. This physical scale implies a causal variability time scale of $\sim 14$ days assuming a $2250$ km~s$^{-1}$ terminal wind velocity, e.g., a time scale significantly beyond the orbital time scale. The variability we observe in HD\,96670, on the other hand, takes place on time scales of only a few days, within the orbit (e.g., between observations 5 and 6; Figure \ref{fig:LC}). The emission therefore varies too quickly to arise fully from thermal wind emission. 

The main alternative explanation is that a wind-collision region is responsible for the radio emission at all orbital phases. In this picture, the shock that forms in the collision region accelerates electrons, leading to radio synchrotron emission \citep{longair2011}. Simultaneously, it heats the wind plasma, leading to X-ray emission, in line with the harder and brighter X-ray spectrum of HD 96670 compared to a single O star \citep[e.g.,][]{2016AdSpR..58..761R}. The presence of radio and X-ray emission from the triple system does not, apriori, reveal which winds collide: the two winds in the inner, $5.28$-day binary or their combined outflow and the wind from the tertiary. Phase-locked variability with an $5.28$-day period in both radio and X-rays strongly suggests that the colliding-wind region in HD 96670 lies within the inner binary, similar to what is observed in Cyg OB2 No. 8A \citep{2010A&A...519A.111B}: a low-eccentricity $21.9$-day binary showing phase-locked radio and X-ray variability of comparable amplitude and an apparent anti-correlation between the two. This contrasts with other triple systems, where the collision is instead invoked between the inner binary's combined outflow and the tertiary's wind \citep[e.g., $\delta$\,Ori\,A, $\sigma$\,Ori\,AB, Plaskett's star, WR48, HD\,150136, HD\,152623, HD\,167971, WR\,133, Cyg\,OB2-5, and Cyg\,OB2-335;][]{2002MNRAS.335.1069H,2008A&A...489..713L,2008ApJ...679.1478K,2013A&A...558A..28D,2015ApJ...799..169S,2017A&A...601A..34L,2019A&A...623A.163D,2024A&A...687A.197R}.

For a wind-collision region to form in the inner binary, the stripped star should launch a sufficiently strong wind to balance the O star's wind before it reaches its surface. The wind-collision region will form at a distance $D/a = \eta^{0.5}/(1+\eta^{0.5})$ from the stripped star, where $\eta$ is the ratio of the wind momentum $\dot{M}v$ of the stripped star to that of the O star. To ensure that $D/a > R_*/a$, where $R_*$ is the size of the stripped star, the stellar and orbital parameters reported by \citet{2025A&A...696A..84N} necessitate $\eta > 7\times10^{-4}$. The mass loss rates of O6I to O9I stars typically lie in the range $\log \dot{M} \approx -6.7$ to $-5.7$ \citep{1996A&A...305..171P,2018A&A...613A..12M,2021A&A...655A..67H}. The formation of the wind collision region therefore requires that the stripped star mass loss rate is, at least, $1.5\times10^{-10}$ to $1.5\times10^{-9}$ $M_\odot$/yr. This quoted range corresponds to the range in O star mass loss rates and assumes equal wind velocities; unequal velocities increase the minimum rate by the velocity ratio $v_{O}/v_{\rm stripped}$.

We can rule out a hybrid scenario, where the fainter base level (phase $\sim 0 - 0.5$) arises from thermal wind emission while the additional emission (phase $\sim 0.5 - 1.0$) originates in a variable intra-binary wind collision. Again, the spectral shape during the fainter states is inconsistent with a dominant thermal wind. Secondly, the eccentricity of the binary system is relatively low, at $e = 0.103$. At such low eccentricity, orbital changes in free-free absorption or wind collision strength will be relative minor: therefore, we deem it unlikely and highly fine-tuned that the shock emission changes between undetectable and equally bright as the thermal component in a small fraction of the orbit. Moreover, the wind density required to explain the fainter emission as optically-thick free-free emission would render the wind's radio photosphere $\sim 2$ orders of magnitude larger than the inner binary; therefore, no radio emission from the wind collisions should be visible at any orbital phase (see Section \ref{sec:disc1b} for a more quantitative discussion on absorption). 

\subsection{The radio spectrum: free-free absorption or Razin suppression?}
\label{sec:disc1b}

The key challenge for the inner-binary-shock scenario is that the emission has to escape the dense wind environment without being completely absorbed. However, in our observations of HD\,96670, we observe a flat spectrum in all epochs in the $4-12$ GHz band. As free-free absorption suppresses the emission at low frequencies, such absorption may instead explain the radio spectral shape for HD\,96670. In this Section, we will explore this explanation dominated by free-free absorption, as well as an alternative explanation: Razin suppression of low-frequency emission, combined with negligible absorption. While both may be at play at the same time, we discuss them individually due to the limited signal-to-noise of the radio spectra. 

For the following discussion, let us clarify that we will use a highly simplified model compared to more sophisticated models in the literature \citep[e.g.,][]{2016A&A...591A.139D}. One key simplification that we will make is that we ignore the large spatial extent -- especially compared to the orbital separation -- of the wind collision region and the absorption region. As a result, we aim to describe the typical observed behaviour of HD 96670, but do not model its orbital variability. Future observations at radio and X-ray wavelengths may allow for more complex modeling; for this first study, we focus on the order-of-magnitude inferences that can be made in our simplification.

For free-free absorption, we can write the optical depth as follows \citep{1967ApJ...147..471M}:

\begin{equation}
    \tau_{\rm FFA} = 8.24\times10^{-2} \left(\frac{\nu}{1\text{ GHz}}\right)^{-21/10} \left(\frac{T_e}{\text{K}}\right)^{-27/20} \int_{\rm LOS} \left(\frac{n_e(l)}{\text{cm}^{-3}}\right)^{2} \frac{dl}{\text{pc}}\text{ .}
    \label{eq:tauff}
\end{equation}

\noindent  where $\nu$ is the photon frequency, $T_e$ is the electron temperature of the absorbing medium (assumed to be constant), $n_e$ is the electron density, and $l$ is the coordinate along the line of sight (LOS) from the emitting region to observing. By definition, $\tau_{\rm FFA}(\nu = \nu_{\rm FFA}) \equiv 1$. This optical depth will cause the intrinsic radio spectrum to be suppressed by a factor $e^{-\tau_{\rm FFA}}$. Intrinsically, the intra-binary shock will emit a power law spectrum of the shape $F_\nu \propto \nu^{\alpha_{\rm shock}}$. Given the definition of $\tau_{\rm FFA}$ above, we can therefore define the equation for an absorbed shock spectrum as
\begin{equation}
    F_\nu = F_0 \nu^{\alpha_{\rm shock}} e^{-(\nu/\nu_{\rm FFA})^{-2.1}} \text{ .}
\end{equation}
To test whether this free-free scenario can realistically explain our observations of HD\,96670, we fit this model shape to all six spectra. As these fits are for demonstratory purposes, we fix $\alpha = -0.7$ as a standard shock spectrum from diffusive shock acceleration: it corresponds to a standard accelerated particle energy distribution $N(E) \propto E^{-2.2}$ \citep{longair2011}. We then fit the flux density normalization $F_0$ and the logarithm of the turnover frequency $\log \nu_{\rm FFA}$. After performing the fit for each epoch, we draw $10^5$ iterations of the fitted model from the best-fit parameters and the covariance matrix (thereby accounting for the high degree of correlation between the two parameters), and calculate the $16^{\rm th}$ and $84^{\rm th}$ percentiles of these model iterations to approximate their $1\sigma$ confidence intervals. The resulting fits are shown in Figure \ref{fig:allspectra}, while the parameters are listed in Table \ref{tab:spectralfits}.

\begin{table}
\caption{Radio spectral fit parameters.} 
\centering
\renewcommand{\arraystretch}{1.3}
    \setlength{\tabcolsep}{6pt}
	\begin{tabular}{c|cc|cc}
    \hline
    & \multicolumn{2}{c|}{Free-free absorption} & \multicolumn{2}{c}{Razin suppression} \\
    Epoch & $\log \nu_{\rm FFA}$ & $F_0$ [$\upmu$Jy] & $\log \nu_{\rm R}$ & $F_0$ [$\upmu$Jy] \\
    \hline \hline
    $1$ & $0.6 \pm 0.1$ & $344 \pm 38$ & $0.6 \pm 0.2$ & $446 \pm 107$ \\
    $2$ & $0.7 \pm 0.1$ & $370 \pm 92$ & $0.9 \pm 0.2$ & $630 \pm 291$ \\
    $3$ & $0.5 \pm 0.1$ & $525 \pm 47$ & $0.5 \pm 0.2$ & $670 \pm 112$ \\
    $4$ & $0.7 \pm 0.1$ & $676 \pm 47$ & $0.8 \pm 0.1$ & $1033 \pm 201$ \\
    $5$ & $0.5 \pm 0.1$ & $591 \pm 35$ & $0.6 \pm 0.1$ & $778 \pm 115$ \\
    $6$ & $0.6 \pm 0.2$ & $384 \pm 121$ & $0.7 \pm 0.3$ & $591 \pm 337$ \\
    \hline \hline
	\end{tabular}
    \tablefoot{The fitted spectral parameters for the free-free absorption and the Razin suppression models. In these fits, we have set the intrinsic shock spectral shape to $\alpha = -0.7$. The logarithm of the frequency is $\log_{10}$ of the frequency in GHz.} 
\label{tab:spectralfits}
\end{table}

We find that this free-free absorption model can provide acceptable fits to the observed radio spectrum, with turnover frequencies of the order $3-5$ GHz. The exact value will also be dependent on the intrinsic shock spectrum, which we have fixed here given the limited signal-to-noise per sub-band. However, we can use this order of magnitude of the free-free absorption turnover frequency to investigate the stellar winds in the system. 

To do so, using Equation \ref{eq:tauff}, we need to approximate the integral over the squared electron density along the line of sight. At this point, our simplification introduced earlier, e.g., that we ignore the spatial extent of the emission and absorption regions, comes into play. The binary's semi-major axis $a$ equals $43.4R_\odot$ for the binary parameters in \citet{2025A&A...696A..84N}, which is only $\sim 3$ times the size of the O8.5 (super)giant. Therefore, we approximate the path that the shock's radio emission traverses as starting at a distance $r \approx a$ from the star and traveling radially through its wind. This assumption is most accurate when the stripped star is close to conjunction; importantly, it may not hold when the emission region is located nearly behind the primary star. In this approximation, we can write the integral above as

\begin{equation}
    \int_{\rm LOS} n_e^2(l) dl \approx \int_{a}^{\infty} n_e^2(r)dr \text{ .}
\end{equation}

\noindent From mass conservation, we can write that $\rho(r) = \dot{M}_{\rm wind} / 4\pi r^2 v(r)$, where $\dot{M}_{\rm wind}$ and $v(r)$ are the wind mass loss rate and velocity profile. Assuming that the wind has reached its terminal velocity $v_\infty$ across most of the line of sight (e.g., $v(r) = v_\infty$), we can write 

\begin{equation}
    n_e(r) = 1.4\times10^{-3} \text{ cm}^{-3} \left(\frac{\dot{M}_{\rm wind}}{10^{-6} M_\odot/\text{yr}}\right) \left(\frac{v_\infty}{2250 \text{ km s}^{-1}}\right)^{-1} \left(\frac{r}{\text{pc}}\right)^{-2} \text{ .}
    \label{eq:density}
\end{equation}

\noindent Combining this wind density profile with the approximate integral and the definition of $\tau_{\rm FFA} = 1$, we finally find:

\begin{equation}
    \left(\frac{\dot{M}_{\rm wind}}{M_\odot/\text{yr}} \right)\left(\frac{v_\infty}{\text{km s}^{-1}} \right)^{-1} \approx 10^{-11} \left(\frac{\nu_{\rm FFA}}{10\text{ GHz}} \right)^{\frac{21}{20}} \left(\frac{T_e}{10^4\text{ K}} \right)^{\frac{27}{40}} \left(\frac{a}{43.4R_\odot} \right)^{\frac{3}{2}} 
    \label{eq:main}
\end{equation}

\noindent Therefore, a wind mass loss rate of the order $\dot{M}_{\rm wind} \approx 2.25\times10^{-8}$ $M_\odot$~yr$^{-1}$ moving at $\sim 2250$ km~s$^{-1}$ renders the wind collision shock observable, with a free-free turnover frequency of the correct order of magnitude. Such wind densities also render any thermal wind emission smaller than the RMS uncertainty in the ATCA observations, making the interpretation internally consistent. In this free-free absorption scenario, the kinetic power of the wind ($P_{\rm wind} \approx 3.6\times10^{34}$ erg~s$^{-1}$ for the values above), needs to be converted to radio emission at an efficiency of $\eta_R \approx 4\times10^{-7}$ in order to match the observed radio luminosity, which is feasible and comparable to other particle-accelerating colliding wind binaries \citep[see e.g.,][for a catalog]{2013A&A...558A..28D}. 

The wind that dominates the line of sight between the wind collision region and the observer may change as a function of orbital phase. However, we do not observe large variations in the inferred free-free absorption frequency across the orbit. Therefore, the free-free absorption calculations done above for the O8.5 (super)giant, can be similarly applied to the stripped helium star. As such, while the current observations are not of sufficient quality to measure the mass loss rate of the stripped helium star, we can make order of magnitude inferences. A mass loss rate of $\sim 10^{-8}$ $M_\odot$~yr$^{-1}$, with the exact value depending on the wind's velocity, would be at least an order of magnitude higher than the upper limits derived by \citet{2023ApJ...959..125G} for the LMC and SMC. To reduce this mass loss rate to the levels inferred in \citet{2023ApJ...959..125G} -- below $10^{-9}$ $M_\odot$/yr -- but leave the radio spectrum similarly absorbed, the wind velocity should be very low ($\lesssim 100$ km~s$^{-1}$) or its temperature unrealistically low (a few hundred K). 

If, instead, the stripped star's wind temperature and velocity are not altered, but the mass loss rate is in line with the LMC and SMC measurements ($<10^{-9}$ $M_\odot$~yr$^{-1}$), we expect $\tau_{\rm FFA} \ll 1$ and therefore a negligible effect of absorption in our spectra. In such an absorption-free scenario, we can explore if Razin suppression can instead explain the observed spectral shapes. The Razin effect occurs when, below the Razin frequency $\nu_{\rm R}$, the beaming necessary in synchrotron emission is suppressed \citep{1966MNRAS.131..237H,longair2011}. The frequency-dependent suppression of the SED is more shallow for the Razin effect and can be approximated as $e^{-\nu^{-1}}$ \citep[see e.g.,][instead of $e^{-\nu^{-2.1}}$ for free-free absorption]{dougherty2003,bloot2022}. To assess this model, we fit the following model to our spectra, again setting $\alpha_{\rm schock} = -0.7$:
\begin{equation}
    F_\nu = F_0 \nu^{\alpha_{\rm shock}} e^{-(\nu/\nu_{\rm R})^{-1}} \text{ .}
\end{equation}
\noindent With this Razin suppression model, we find similarly adequate fits to the absorption scenario, as demonstrated in Figure \ref{fig:allspectra}. We find Razin frequencies between $\sim 3-8$ GHz, although their uncertainties are typically larger than for $\nu_{\rm FFA}$. The intrinsic flux of the shock $F_0$ is systematically higher in the Razin model. 

To interpret the inferred values of the Razin frequency, we consider that its value in Hz is given by

\begin{equation}
    \nu_{\rm R} \approx 20 \text{ } n_e / B \text{ ,}
\end{equation}

\noindent with $n_e$ in cm$^{-3}$ and $B$ in Gauss. As a density estimate $n_e$, we consider that in this Razin-dominated scenario, free-free absorption does not affect the spectra. Using Equations \ref{eq:tauff} to \ref{eq:density}, we find that $\nu_{\rm FFA} \lesssim 1$ GHz necessitates $n_e(r\approx a) \lesssim 3\times10^{6}$ cm$^{-3}$. This density limit implies that 

\begin{equation}
    \nu_{\rm R} \lesssim 60\text{ MHz }\left(\frac{B}{\text{G}}\right)^{-1} \text{ .}
\end{equation}

\noindent As a result, $B \lesssim 10^{-2}$ G is required to explain our inferred range of $\nu_{\rm R}$ values. Such magnetic fields are substantially lower than typically inferred for other colliding-wind binaries \citep[e.g.,][]{2025A&A...698A..23B}. As the lower wind mass loss rates in this interpretation also imply lower kinetic power budgets, the Razin suppression scenario requires a higher radio emission efficiency $\eta_R$ than the free-free absorption case. Finally, we note that Razin suppression should also be present in the free-free scenario. Therefore, if free-free absorption is dominant, the magnetic field strength should be substantially higher: in the case of $\nu_{\rm FFA} \approx 5$ GHz and $B = 10^{-2}$ G, the Razin frequency becomes $\nu_{\rm R} \gg 10$ GHz, and no emission should be detectable at all. 

From theoretical modeling \citep[e.g.,][]{2016A&A...591A.139D,2020MNRAS.494.6043D}, it is expected that the fraction of available power transferred to accelerated electrons ($f_{{\rm NT},e}$) and the magnetic field energy density ($\propto B^2)$ are inversely proportional. Because $f_{{\rm NT},e}$ scales with the non-thermal contribution to the X-ray flux $F_{\rm X, NT}$, the low magnetic fields required in the Razin scenario predict a relatively strong non-thermal X-ray component. The X-ray spectrum of HD\,96670 can be described, at current data quality, by either two thermal or one thermal and one non-thermal component \citep{2021ApJ...913...48G,2025A&A...696A..84N} -- the latter interpretation may be consistent with a low shock magnetic field, although we cannot draw this conclusion firmly with current radio and X-ray data. 

In summary, our radio observations can be explained by two models: wind mass-loss rates of the order $10^{-8}$ $M_\odot$~yr$^{-1}$ causing substantial free-free absorption of the intrinsic synchrotron emission, or lower mass loss rates in combination with weak magnetic fields and therefore strong Razin suppression. The variability observed in radio can, in both scenarios, be explained through a combination of two factors: firstly, in our order of magnitude calculations above, we assumed a constant level of free-free absorption across the orbit. In reality, the geometry of the wind collision region and its changing orientation compared to the observer will introduce variations in absorption. Moreover, the eccentricity of the binary will contribute: The orbital separation, given the eccentricity of $e = 0.103$, varies by a factor $\sim 1.23$, leading to a orbital variation in the wind densities at their collision region of $\sim 1.5$. These density variations affect the power budget available for diffusive shock acceleration, while also changing the free-free turnover frequency and the Razin frequency. 

\subsection{Implications for future observations and BH searches}
\label{sec:disc2}

To further confirm that the radio and X-ray emission in HD\,96670 arise from the inner binary, several additional observations should be pursued: confirmation of the orbital phase-locking of the variability in both bands, preferably with observations along the same orbits. Broader spectral coverage in radio, especially below $4$ GHz, is equally important: as we demonstrated in this Discussion, both free-free absorption and Razin suppression can explain the ACTA radio spectra, but their predictions diverge at low frequencies. Distinguishing between these two scenarios is a first step at understanding the mass-loss rates in the system. More broadly, joint modeling of future high quality, simultaneous X-ray and radio light curves and spectra, will yield more accurate measurements of the stripped helium star wind. If future observations show that the radio and X-ray variability is not phase locked, radio VLBI observations can be employed to determine whether it it originates instead between the inner binary and its tertiary at a $30$ mas separation. Orbital variability in either flux density or position on this outer orbit will be challenging to detect, as its (unknown) period will be of the order of a century or longer. 

We finish this work with a warning regarding the search for faint, weakly-accreting BHs in Galactic binary systems. The specific radio luminosities observed in our ATCA campaign ($\sim 10^{18}$ erg~s$^{-1}$~Hz$^{-1}$), in combination with the typical X-ray luminosities observed historically ($\sim 10^{32}$ erg~s$^{-1}$), are consistent with the faint end of the BH X-ray -- radio correlation: observations at 1.3 GHz, given its flat spectrum, would have placed the system close to the radio and X-ray detections of the BH X-ray binary MAXI J1820+070 during its outburst decay at similar radio frequencies \citep{2025MNRAS.541.1851B,2026MNRAS.551g1022C}. The level of variability and the flat radio spectrum are also consistent with BH jet phenomenology \citep{fender2004outburststates}. Therefore, lacking the identification of the stripped helium companion star from double eclipses -- rare due to the required inclination -- and extensive spectroscopic studies, our radio observations could instead have been interpreted as further evidence for the BH interpretation. Any future searches for faint BH emission in the radio band \citep[e.g.,][]{2024PASP..136b4203R}, especially with sensitive future telescopes such as the Square Kilometer Array and the Deep Synoptic Array, should therefore be supported by careful multi-wavelength characterization to prevent such incorrect classifications. 

\section*{Data availability}

A Reproduction Package for this paper can be accessed via \textsc{zenodo} (\url{10.5281/zenodo.24933434}) and \textsc{github} (\url{https://github.com/jvandeneijnden/HD96670InRadio}. This package contains all information and scripts necessary to repeat the radio data analysis presented in this paper, as well as reproduce the figures and fits.

\begin{acknowledgements}
The authors are grateful to the referee, whose in-depth and constructive report improved the quality of this paper. The Australia Telescope Compact Array is part of the Australia Telescope National Facility (\url{https://ror.org/05qajvd42}) which is funded by the Australian Government for operation as a National Facility managed by CSIRO. We acknowledge the Gomeroi people as the Traditional Owners of the Observatory site. JvdE was supported by funding from the European Union's Horizon Europe research and innovation programme under the Marie Skłodowska-Curie grant agreement No 101148693 (MeerSHOCKS). JB is supported by an NWO Veni fellowship (VI.Veni.242.199). This publication is part of the project “Coursing through the Galaxy: properties of the fastest explosive stars” with file number 019.252EN.041 of the research programme ENW Rubicon which is (partly) financed by the Dutch Research Council (NWO) under the grant \url{https://doi.org/10.61686/ZJQBC33346}. BM acknowledges financial support from the State Agency for Research of the Spanish Ministry of Science and Innovation, and FEDER, UE, under grant PID2022-136828NB-C41/MICIU/AEI/10.13039/501100011033; an Advanced Grant from the European Research Council (ERC) under the European Union’s Horizon 2020 research and innovation programme (`EuroFlash’; Grant agreement No. 101098079). This research has made use of the Astrophysics Data System, funded by NASA under Cooperative Agreement 80NSSC21M0056. This research has made use of the SIMBAD database, operated at CDS, Strasbourg, France. This work made use of Astropy: \footnote{https://www.astropy.org} a community-developed core Python package and an ecosystem of tools and resources for astronomy \citep{astropy:2013, astropy:2018, astropy:2022}.
\end{acknowledgements}

\bibliographystyle{aa}
\bibliography{main.bib}

\onecolumn

\begin{appendix}
    
\section{Observation details}

In Table \ref{tab:observations}, we list key properties and results from all six ATCA observations. In Table \ref{tab:subbands}, we list the flux density measurements and central frequencies per sub-band, for each epoch.

\begin{table*}
\caption{Summary of the six ATCA observations of HD\,96670.}
\centering
\renewcommand{\arraystretch}{1.3}
    \setlength{\tabcolsep}{6pt}
	\begin{tabular}{lllllll}
    \hline 
        Date [MJD; start $-$ end] & Phase & $F_\nu$ [$\upmu$Jy] & $\alpha$ & Position & Beam & offset and error \\ 
        \hline \hline
\multirow{2}{*}{$61111.48 - 61111.64$} & \multirow{2}{*}{$0.183 \pm 0.015$} & \multirow{2}{*}{$66.6 \pm 7.3$}& \multirow{2}{*}{$-0.24 \pm 0.29$} & 11:07:13.905 & $\ang{;;3.8}\times\ang{;;0.7}$ & $\Delta_{\rm pos} = \ang{;;0.23}$ \\ 
& & & & -59:52:23.24 & PA $= \ang{-3.9}$ & $\sigma_{\rm pos} = \ang{;;0.39}$ \\ \hline
\multirow{2}{*}{$61112.48 - 61112.64$} & \multirow{2}{*}{$0.371 \pm 0.016$} & \multirow{2}{*}{$68.8 \pm 7.4$} & \multirow{2}{*}{$0.28 \pm 0.45$} & 11:07:13.899 & $\ang{;;3.7}\times\ang{;;0.7}$ & $\Delta_{\rm pos} = \ang{;;0.37}$ \\ 
& & & & -59:52:22.92 & PA $= \ang{-3.3}$ & $\sigma_{\rm pos} = \ang{;;0.38}$ \\ \hline
\multirow{2}{*}{$61113.48 - 61113.64$} & \multirow{2}{*}{$0.561 \pm 0.015$} & \multirow{2}{*}{$100.4 \pm 7.7$} & \multirow{2}{*}{$-0.22 \pm 0.16$} & 11:07:13.900 & $\ang{;;3.8}\times\ang{;;0.7}$ & $\Delta_{\rm pos} = \ang{;;0.27}$ \\ 
& & & & -59:52:23.11 & PA $= \ang{-3.2}$ & $\sigma_{\rm pos} = \ang{;;0.38}$ \\ \hline
\multirow{2}{*}{$61114.48 - 61114.64$} & \multirow{2}{*}{$0.750 \pm 0.015$} & \multirow{2}{*}{$110.9 \pm 7.2$} & \multirow{2}{*}{$0.09 \pm 0.27$} & 11:07:13.896 & $\ang{;;3.7}\times\ang{;;0.7}$ & $\Delta_{\rm pos} = \ang{;;0.30}$ \\ 
& & & & -59:52:23.08 & PA $= \ang{-2.3}$ & $\sigma_{\rm pos} = \ang{;;0.37}$ \\ \hline
\multirow{2}{*}{$61115.48 - 61115.64$} & \multirow{2}{*}{$0.939 \pm 0.015$} & \multirow{2}{*}{$123.9 \pm 11.1$} & \multirow{2}{*}{$-0.16 \pm 0.18$} & 11:07:13.902 & $\ang{;;4.1}\times\ang{;;0.8}$ & $\Delta_{\rm pos} = \ang{;;0.60}$ \\ 
& & & & -59:52:22.63 & PA $= \ang{-1.3}$ & $\sigma_{\rm pos} = \ang{;;0.42}$ \\ \hline
\multirow{2}{*}{$61116.48 - 61116.64$} & \multirow{2}{*}{$0.129 \pm 0.015$} & \multirow{2}{*}{$65.3 \pm 7.6$} & \multirow{2}{*}{$0.09 \pm 0.46$} & 11:07:13.910 & $\ang{;;3.9}\times\ang{;;0.8}$ & $\Delta_{\rm pos} = \ang{;;0.32}$ \\ 
& & & & -59:52:23.45 & PA $= \ang{0.4}$ & $\sigma_{\rm pos} = \ang{;;0.40}$ \\ \hline
\hline
	\end{tabular}
	\tablefoot{We list the start and end MJD, corresponding orbital phase according to the definition used in the main paper, the flux density $F_\nu$ and radio spectral index $\alpha$, the best-fit source position, beam size and orientation, and positional offset compared to the \textit{Gaia} DR3 position and the radio position uncertainty. To calculate the phases, we set $T_0 = 2460064.890$ JD and $P=5.28388$ days, following \citet{2025A&A...696A..84N}. All measured values (e.g., the final five columns) are determined by imaging the entire bandwidth of the ATCA/BIGCAT observations.}
\label{tab:observations}
\end{table*}

\begin{table}
\caption{Results per sub-band.}
\centering
\renewcommand{\arraystretch}{1.3}
\setlength{\tabcolsep}{6pt}
\begin{tabular}{ccc|ccc}
\hline
Epoch & Centroid Frequency [GHz] & Flux density [$\upmu$Jy] &
Epoch & Centroid Frequency [GHz] & Flux density [$\upmu$Jy] \\
\hline \hline
\multirow{4}{*}{1} & 5.056 & $64.8 \pm 16.7$ &
\multirow{4}{*}{4} & 5.184 & $95.5 \pm 15.7$ \\
 & 6.592 & $78.1 \pm 14.7$ & & 6.848 & $122.9 \pm 14.6$ \\
 & 8.128 & $64.4 \pm 14.2$ & & 8.448 & $114.6 \pm 13.5$ \\
 & 9.792 & $59.5 \pm 13.4$ & & 10.240 & $105.9 \pm 15.8$ \\
\hline
\multirow{4}{*}{2} & 5.056 & $55.4 \pm 17.6$ &
\multirow{4}{*}{5} & 5.056 & $119.3 \pm 19.2$ \\
 & 6.592 & $45.3 \pm 13.9$ & & 6.592 & $125.1 \pm 19.9$ \\
 & 8.128 & $70.8 \pm 14.3$ & & 8.128 & $117.6 \pm 25.0$ \\
 & 9.792 & $58.7 \pm 13.2$ & & 9.792 & $98.2 \pm 31.1$ \\
\hline
\multirow{4}{*}{3} & 5.120 & $112.7 \pm 15.6$ &
\multirow{4}{*}{6} & 5.056 & $74.2 \pm 15.5$ \\
 & 6.784 & $113.7 \pm 14.3$ & & 6.592 & $51.3 \pm 14.5$ \\
 & 8.448 & $94.3 \pm 14.7$ & & 8.128 & $83.0 \pm 15.3$ \\
 & 10.176 & $102.6 \pm 18.1$ & & 9.792 & $69.2 \pm 17.4$ \\
\hline \hline
\end{tabular}
\tablefoot{The centroid frequencies of the four subbands analysed per observation, and the measured flux densities. Due to minor differences in flagging, the centroid frequencies can differ slightly.}
\label{tab:subbands}
\end{table}

\end{appendix}
\end{document}